\documentclass[conference]{IEEEtran}
\usepackage{cite}
\usepackage{amsmath,amssymb,amsfonts}
\usepackage{algorithmic}
\usepackage{graphicx}
\usepackage{textcomp}
\usepackage[dvipsnames]{xcolor}
\usepackage{subcaption,enumitem}

\def\BibTeX{{\rm B\kern-.05em{\sc i\kern-.025em b}\kern-.08em
T\kern-.1667em\lower.7ex\hbox{E}\kern-.125emX}}

\usepackage{amsthm, thmtools}
\newtheoremstyle{sltheorem}
                {}          % Space above
                {}          % Space below
                {\slshape}  % Body font
                {}          % Indent amount
                {\bfseries} % Head font
                {.}         % Punctuation after head
                { }         % Space after theorem head
                {}          % Theorem head spec
\theoremstyle{sltheorem}
\declaretheorem{theorem, definition, remark, note, corollary, lemma}

\usepackage{xspace}
\usepackage{bbm}
\usepackage{bm}
\usepackage{amsmath, amsfonts, mathtools, amsthm, amssymb}

\newcommand{\Nc}{\mathcal{N}}

\newcommand{\Uc}{\mathcal{U}}

\newcommand{\Xv}{{\bf X}}

\DeclareMathOperator\E{E}
\def\textiid{i.i.d.\@\xspace}
\newcommand\iid{\ifmmode\text{ i.i.d. } \else \textiid \fi}

\DeclarePairedDelimiter\norm{\lVert}{\rVert}

\DeclarePairedDelimiter\bracks{\lbrack}{\rbrack}

\newcommand{\Z}{\mathbb{Z}}

\renewcommand{\E}[1]{{\mathrm{E}}\bracks*{#1}}

\usepackage{hyperref}
\hypersetup{
    colorlinks,
    linkcolor={Blue},
    citecolor={Purple},
    urlcolor={black}
}

\begin{document}

\title{On the Optimality of Neural Compression  for Structured Stationary Sources}

\author{
\IEEEauthorblockN{Ali Zafari}
\IEEEauthorblockA{\textit{Rutgers University} \\
ali.zafari@rutgers.edu}
\and
\IEEEauthorblockN{ Jinheng Zhang}
\IEEEauthorblockA{\textit{University of Pennsylvania} \\
jinhengz@seas.upenn.edu}
\and
\IEEEauthorblockN{Shirin Saeedi Bidokhti}
\IEEEauthorblockA{\textit{University of Pennsylvania} \\
saeedi@seas.upenn.edu}
\and
\IEEEauthorblockN{Shirin Jalali}
\IEEEauthorblockA{\textit{Rutgers University} \\
shirin.jalali@rutgers.edu}
}

\maketitle

\begin{abstract}
Neural compression (NC) algorithms achieve impressive performance in image and video compression. However, their operational limits remain poorly understood, and there is limited guidance for architectural design in relation to source distribution and structure. In this work, we focus on one-dimensional stationary sources, including i.i.d., first-order Gauss-Markov, sparse Gaussian, and piecewise-constant processes. For each class, we study the rate-distortion performance of standard NC algorithms across low and high rates and examine the role of entropy models and active latent representations.

We demonstrate high-rate suboptimality of standard NC algorithms in compressing structured sources whose information dimension is strictly smaller than one. For such sources, empirically optimized NC codes saturate at high resolution, leading to a growing gap to the optimal rate-distortion function, whereas perturbing the source with small additive noise restores unit information dimension and eliminates saturation. By analyzing active latent entropies and comparing expressive entropy models, we show that while prior mismatch accounts for much of the gap in memoryless structured sources such as sparse Gaussian sources, the learned transforms limit performance when temporal memory is present, as in piecewise-constant sources. Finally, decoupling discrete spike or jump location coding from continuous amplitude coding significantly improves performance, yielding codes that track the optimal rate-distortion function within a bounded gap.
\end{abstract}


\section{Introduction}
Nonlinear transform coding (NTC)~\cite{balle2020nonlinear} have demonstrated superior rate-distortion performance in compressing a wide range of high dimensional sources including natural images and video~\cite{yang2023intro}. These learnable compression algorithms have outperformed hand-engineered compression codes, though their internal coding mechanisms are not yet well-understood, even for sources with known optimal compression schemes.  In particular, it is unclear when standard neural compressors can discover and efficiently encode a source's low-dimensional structure, and which components limit their performance.

\begin{figure}
    \centering
    \includegraphics[width=0.6\linewidth]{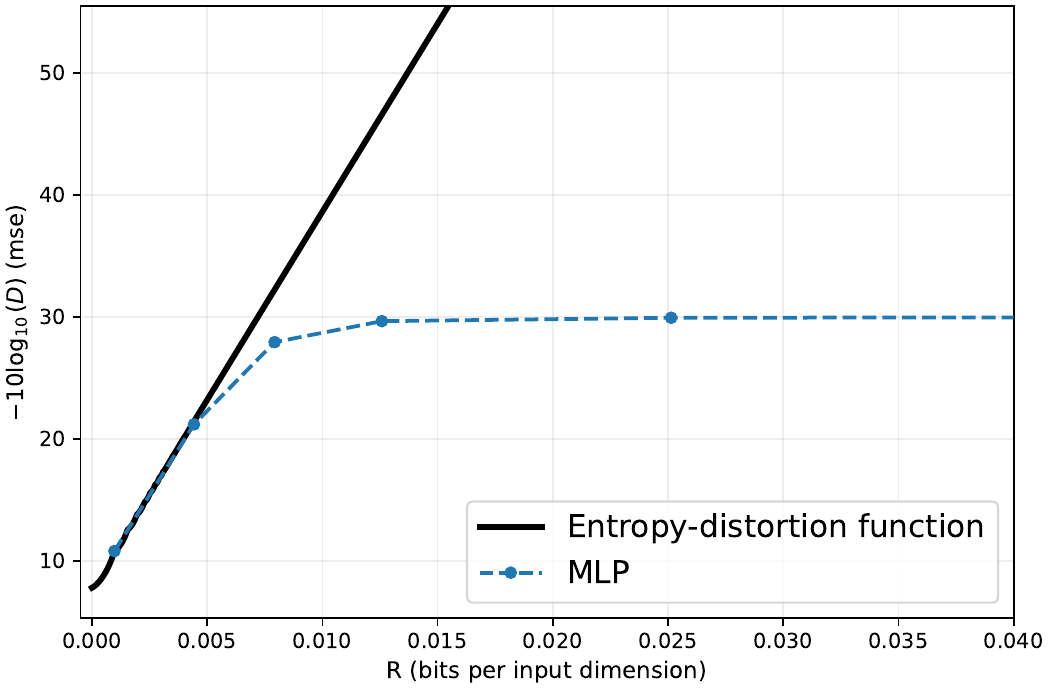}
    \caption{Compressing Sawbridge source \cite{wagner2021sawbridge} (sampled evenly at 1024 points) with an MLP network consisting three fully-connected layers of 100, 100, and 10 nodes, a symmetric decoder and factorized prior entropy model\cite{ballé2018variational}.}
    \label{fig:sawbridge-original}
\end{figure}

Recent studies have begun to identify limitations of neural compression algorithms, demonstrating suboptimal rate-distortion performance even for stylized sources with simple statistical structures~\cite{bhadane2022manifold,ozyilkan2026softbinary}. Interestingly, even for the Sawbridge source, for which neural compression was shown to achieve nearly optimal performance over the rates studied in~\cite{wagner2021sawbridge}, the performance of a standard neural compressor saturates at higher rates, leading to a growing gap to the optimal rate-distortion function, as shown in Fig.~\ref{fig:sawbridge-original}. This observation raises fundamental questions: For which classes of sources do existing neural compression schemes fail to approach the optimal rate-distortion performance at high rates? What properties of the source give rise to such limitations, and which components of the neural compressor are responsible?

In this work, we investigate these questions by studying the rate-distortion performance of standard neural compression algorithms on several classes of stationary stochastic sources commonly used in signal processing and information theory. We first consider i.i.d. and first-order Gauss-Markov sources, whose information dimension equals one, and then examine sparse Gaussian and piecewise-constant sources, whose information dimension is strictly less than one. We observe that while neural compression exhibits no significant high-rate saturation for the former, a growing gap to optimal performance emerges for the latter. Furthermore, adding small independent Gaussian noise to a sparse source restores unit information dimension and eliminates the observed saturation. To understand the causes of this behavior, we examine the learned latent representations and compare different entropy models. For the memoryless sparse Gaussian source, we find that much of the gap arises from a mismatch between the learned prior and the actual latent distribution, and can be reduced by replacing the learned prior with an empirical one. For the piecewise-constant source with memory, however, improved entropy models do not eliminate the gap, suggesting limitations in the learned transforms themselves. Finally, we show that separately encoding discrete spike or jump locations and continuous amplitudes substantially improves compression performance, approaching the optimal rate-distortion tradeoff over the rates considered.

{\bf Related work.} Previous work has investigated neural compression of stylized sources with known information-theoretic limits. Wagner and Balle~\cite{wagner2021sawbridge} studied the Sawbridge source~\cite{donoho1998data} and showed that an MLP-based neural compressor with a factorized prior entropy model~\cite{ballé2018variational} achieves nearly optimal performance over the rates considered, substantially outperforming linear transform coding. In contrast, Bhadane et al.~\cite{bhadane2022manifold} demonstrated high-rate suboptimality for the circle and Ramp sources, relating it to the difficulty of learning discontinuous mappings using continuous neural transforms. Several works have investigated and proposed approaches to mitigate
various sources of suboptimality in NTC, including limitations of
entropy models
\cite{ballé2018variational,de2024fourier},
the mismatch between quantization during training and evaluation
\cite{agustsson2020universally,guo2021soft},
and the inability of scalar quantization to fully exploit vector
quantization gains
\cite{feng2023nvtc,zhang2023lvqac,lei2025approaching}.
More recently, \"{O}zy{\i}lkan  et al.~\cite{ozyilkan2026softbinary}
proposed an alternative coding framework based on channel simulation to address
 these limitations. While much of the previous work has focused on improving the
 performance of NTC, we are concerned with a more pronounced
form of suboptimality, where the performance of neural compression saturates
at high rates, leading to an increasingly large gap to the
rate-distortion function. We observe this phenomenon for
structured sources whose information dimension is strictly
smaller than one.

\section{Preliminaries}
This section describes the neural compression network and categorizes the sources studied in this work based on their \emph{information dimension}.

\subsection{Neural compression}\label{sec:prelim-neural-compression}

\begin{figure}
    \centering
    \includegraphics[width=0.8\linewidth]{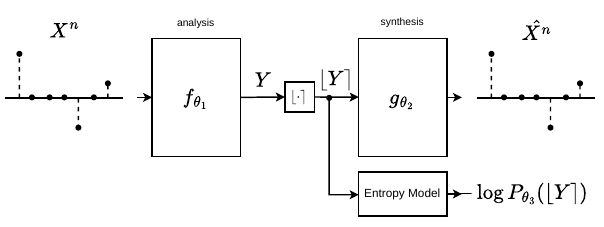}
    \caption{Neural compression scheme.}\vspace{-15pt}
    \label{fig:ntc}
\end{figure}

Neural compression networks consist of three main components: an analysis transform or encoder $f_{\theta_1}$, a synthesis transform or decoder $g_{\theta_2}$, and an entropy model or learnable prior distribution $\mathrm{P}_{\theta_3}$. Parameters ${\bm\theta}=\{\theta_1,\theta_2,\theta_3\}$ are optimized to minimize the following rate-distortion performance:
\begin{equation*}
    \min_{{\bm\theta}}\; \E{\frac{1}{n}\norm*{X^n-\hat{X}^n}_2^2 - \lambda \log_2\mathrm{P}_{\theta_3}(\lfloor Y\rceil)},
\end{equation*}
where $Y=f_{\theta_1}(X^n)$ is the latent code and $\hat{X}^n=g_{\theta_2}(\lfloor Y\rceil)$ is the reconstruction of a given input $X^n$. Fig.~\ref{fig:ntc} shows the block diagram of the neural compression scheme, with scalar quantization (rounding to the nearest integer) applied component-wise to the latent code $Y$.

Various architectures have been used in the literature for the encoder and decoder, including multilayer perceptrons (MLPs)~\cite{wagner2021sawbridge}, convolutional networks~\cite{ballé2018variational}, variants of vision transformers~\cite{zhu2022transformer}, and combinations of the latter two~\cite{liu2023mixed}. To keep the architecture simple and avoid introducing structure-specific inductive biases, we use MLPs for both the encoder and decoder. 
The neural compression networks in this work consist of three fully connected layers for each of the encoder and decoder, with 1000 nodes per layer. The learning-based prior over the latent code is the factorized prior~\cite{ballé2018variational}, which assumes independence across latent dimensions. We use the Adam optimizer for training, with an initial learning rate of $10^{-4}$. The input dimension for all sources  is $n=100$, except for the Sawbridge source, for which $n=1024$.

\subsection{Information dimension}

We categorize the sources studied in this work based on their
\emph{information dimension}, originally introduced by
R\'enyi~\cite{renyi1959dimension}. This measure characterizes
the growth of quantized entropy as the quantization resolution
increases. Wu and Verd\'u~\cite{wu2010renyi} established its
fundamental role in almost-lossless analog compression.
For stationary stochastic processes, we use the following
definition~\cite{jalali2017universal}.

\begin{definition}[Information dimension]
For a stationary process $\Xv=\{X_i\}_{i\in\Z}$, let
$[X_i]_m=\lfloor mX_i\rfloor/m$ denote uniform quantization
with step size $1/m$. The upper and lower information
dimensions are defined as
\begin{align*}
\bar{\mathrm{d}}(\Xv)
&=\lim_{k\to\infty}\limsup_{m\to\infty}
\frac{\mathrm{H}([X_{k+1}]_m\mid[X^k]_m)}{\log_2 m},\\
\underline{\mathrm{d}}(\Xv)
&=\lim_{k\to\infty}\liminf_{m\to\infty}
\frac{\mathrm{H}([X_{k+1}]_m\mid[X^k]_m)}{\log_2 m},
\end{align*}
where $[X^k]_m=([X_1]_m,\ldots,[X_k]_m)$.
When these quantities coincide, their common value
is denoted by $\mathrm{d}(\Xv)$.
\end{definition}

For an i.i.d.\ discrete-continuous mixture, information dimension equals the probability of drawing from the continuous component. For example, if $X_i\sim\mathrm{Unif}[0,1]$, then $\mathrm{H}([X_{k+1}]_m\mid[X^k]_m)
=\log_2 m$, and hence $\mathrm{d}(\Xv)=1$.
In contrast, for the sparse source $X_i=B_iU_i$, with
independent $B_i\sim\mathrm{Bern}(q_0)$ and
$U_i\sim\mathrm{Unif}[0,1]$, $\mathrm{H}([X_{k+1}]_m\mid[X^k]_m)
=q_0\log_2 m+O(1)$ which implies that 
$\mathrm{d}(\Xv)=q_0.$

A closely related measure of source complexity is the 
\emph{rate-distortion dimension} (RDD), defined as $\mathrm{dim}_R(\Xv)
=\lim_{D\to 0}{2R(D)}/\log_2(1/D),$
where $D$ denotes the squared-error distortion~\cite{kawabata1994rate}. Under suitable 
regularity conditions, the RDD of a stationary stochastic 
process coincides with its information 
dimension~\cite{rezagah2017compression}. We exploit this 
connection later to characterize the optimal asymptotic 
slope of the rate-distortion curve in the low-distortion 
regime.

In this work, we refer to sources with $\mathrm{d}(\Xv)<1$
as \emph{structured} and those with $\mathrm{d}(\Xv)=1$
as \emph{unstructured}.

\section{High-rate Saturation in Neural Compression}

\begin{figure}
    \centering
    \begin{subfigure}{0.24\textwidth}
        \centering
        \includegraphics[width=\linewidth]{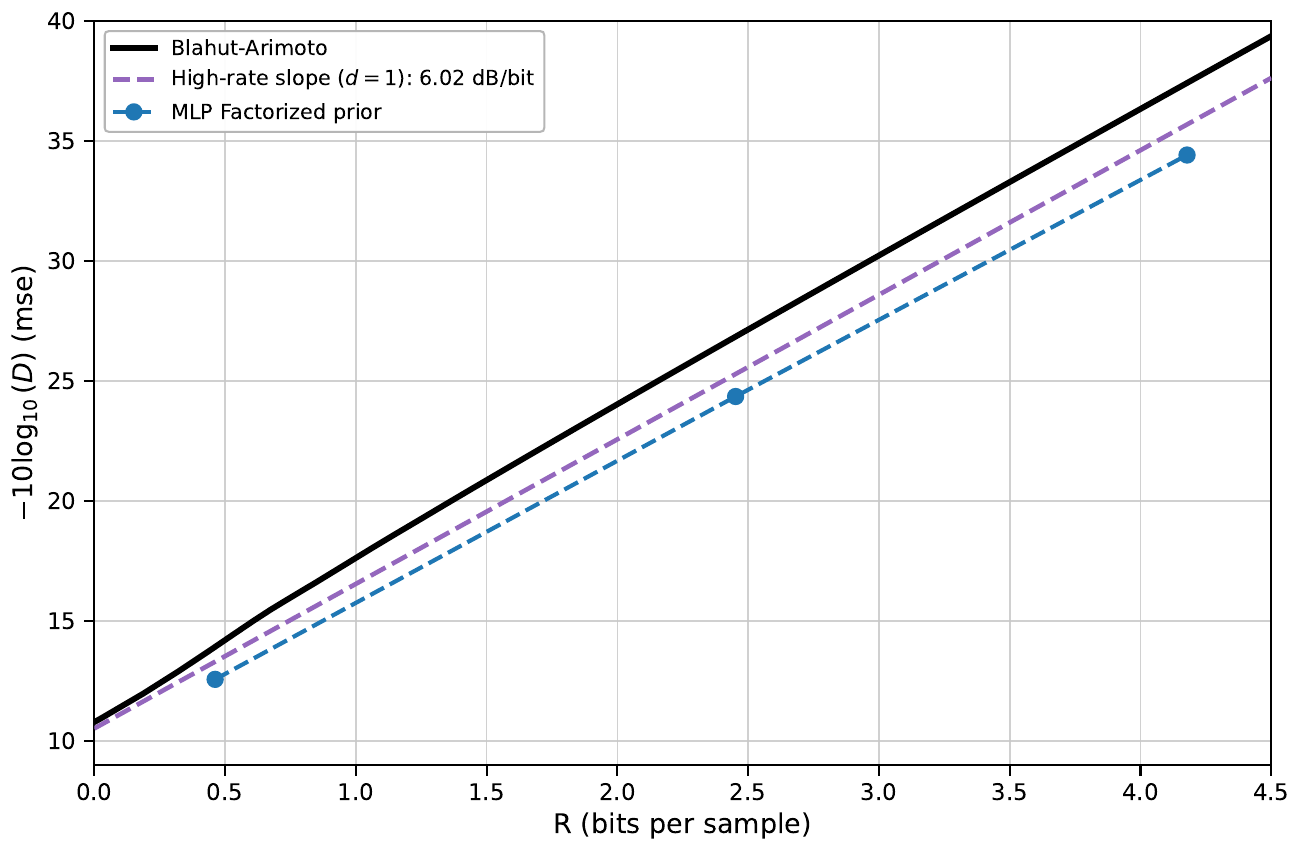}
    % \caption{Uniform [0,1].} 
    \end{subfigure}
    \hfill
    \begin{subfigure}{0.24\textwidth}
        \centering
        \includegraphics[width=\linewidth]{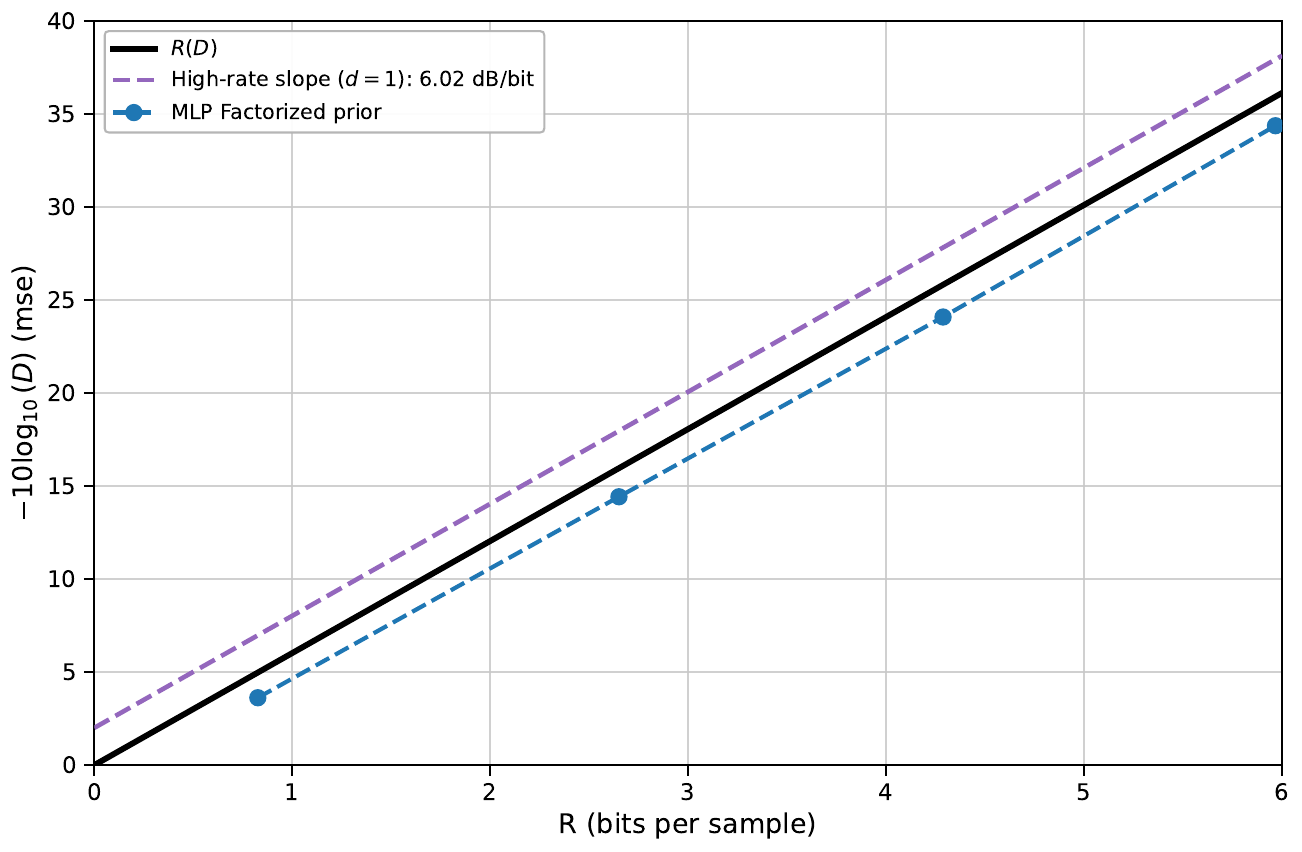}
        % \caption{.} 
    \end{subfigure}
    
    \caption{Rate-distortion plot for i.i.d. Uniform [0,1] (left) and Standard Gaussian $\Nc(0, 1)$ (right) source ($n=100$).}
    \label{fig:rate-distortion-iid}
\end{figure}

We first consider two memoryless sources: (i) an i.i.d.\ uniform source over $[0,1]$ and (ii) an i.i.d.\ standard Gaussian source $\Nc(0,1)$. As shown in Fig.~\ref{fig:rate-distortion-iid}, neural compression closely follows the slope of the rate-distortion function, with a nearly constant gap to the theoretical limits. In particular, unlike for the Sawbridge source, no significant saturation is observed at high rates.

\begin{figure}
    \centering
    \includegraphics[width=0.6\linewidth]{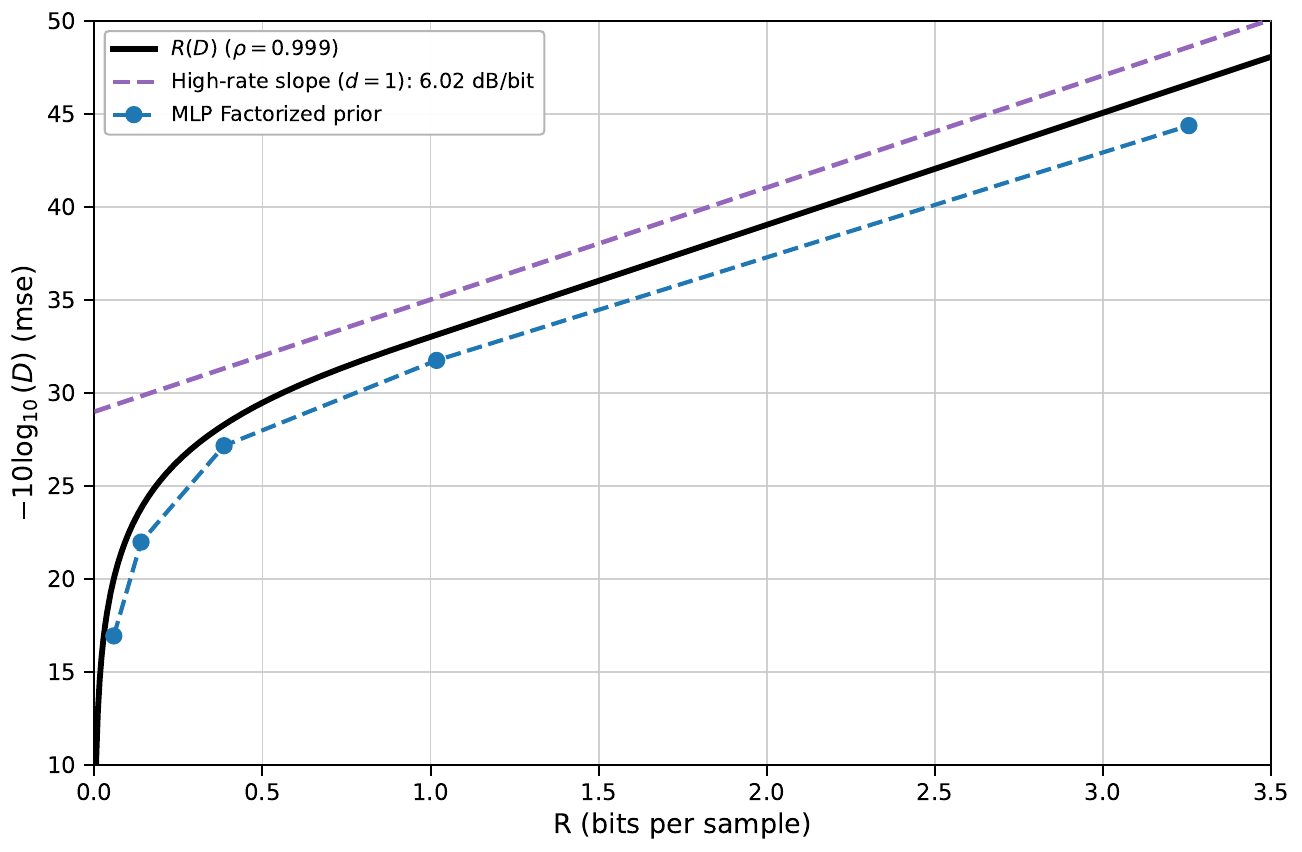}
    \caption{Rate-distortion plot for Gauss-Markov source with $\rho=0.999$ ($n=100$). $n$-th order rate-distortion function from \cite{gray1970information}.}\vspace{-12pt}
    \label{fig:rate-distortion-gauss-markov}
\end{figure}

Next, we consider a stationary Gauss-Markov source $\Xv =(X_i)_{i=1}^{\infty}$, where $X_1\sim\Nc(0,1)$ and, for $i>1$,  $X_i=\rho X_{i-1}+W_i,$ with $0<\rho<1$ and $W_i\stackrel{\rm i.i.d.}{\sim}\Nc(0,1-\rho^2)$, independent of $X_1$. As shown in Fig.~\ref{fig:rate-distortion-gauss-markov}, even for a highly correlated source ($\rho=0.999$), neural compression closely follows the theoretical rate-distortion curve, with no significant saturation at high rates. Thus, the presence of memory alone does not appear to lead to high-rate saturation.

These observations suggest that, for sources with full information dimension, standard neural compression schemes can capture the high-rate behavior of the rate-distortion function, even in the presence of strong statistical dependencies.

\begin{figure}[t]
    \centering
    \begin{subfigure}{0.48\linewidth}
        \centering
        \includegraphics[width=\linewidth]
        {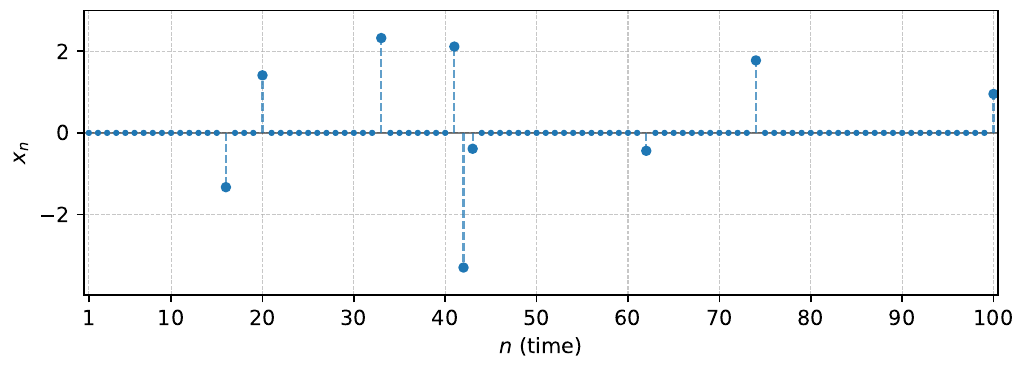}
    \end{subfigure}
    \hfill
    \begin{subfigure}{0.48\linewidth}
        \centering
        \includegraphics[width=\linewidth]
        {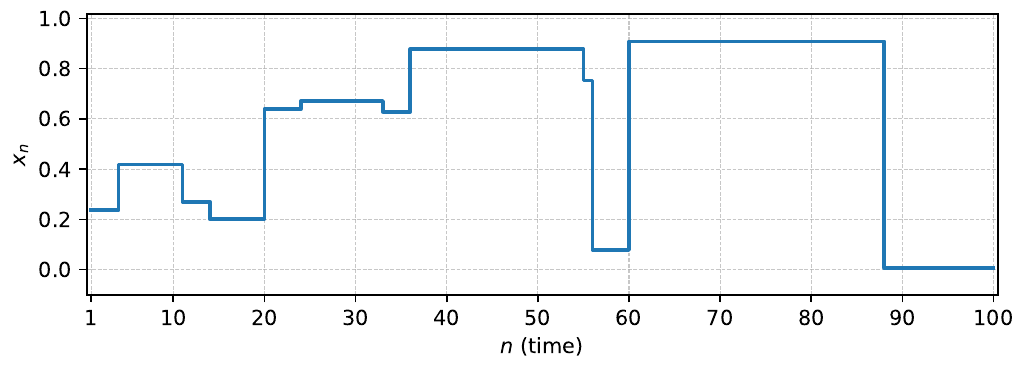}
    \end{subfigure}
    \caption{Sample realizations of the sparse Gaussian
    (left) and piecewise-constant (right) sources with
    $q_0=0.1$.}
    \label{fig:sample}
\end{figure}

We next consider sources with information dimension strictly less than one. We focus on two such sources commonly used in signal processing and compressed sensing: a memoryless sparse Gaussian source and a piecewise-constant source with memory. Sample realizations  are shown in Fig.~\ref{fig:sample}.

\textbf{Sparse Gaussian source.}
Consider an i.i.d.\ process $\Xv=(X_i)_{i\in\Z}$ with $X_i\sim(1-q_0)\delta_0+q_0\Nc(0,1/q_0),$
where $q_0\in(0,1)$ denotes the probability of a nonzero sample. The information dimension of this source is $\mathrm{d}=q_0$. A length-$n$ realization can be represented by a binary support sequence and, on average, $nq_0$ continuous-valued samples. Thus, despite the ambient
dimension being $n$, only a fraction $q_0$ of the samples, on average, require increasingly fine quantization as the distortion decreases.

\begin{figure}
    \centering
    \begin{subfigure}{0.4\textwidth}
        \centering
        \includegraphics[width=\linewidth]
        {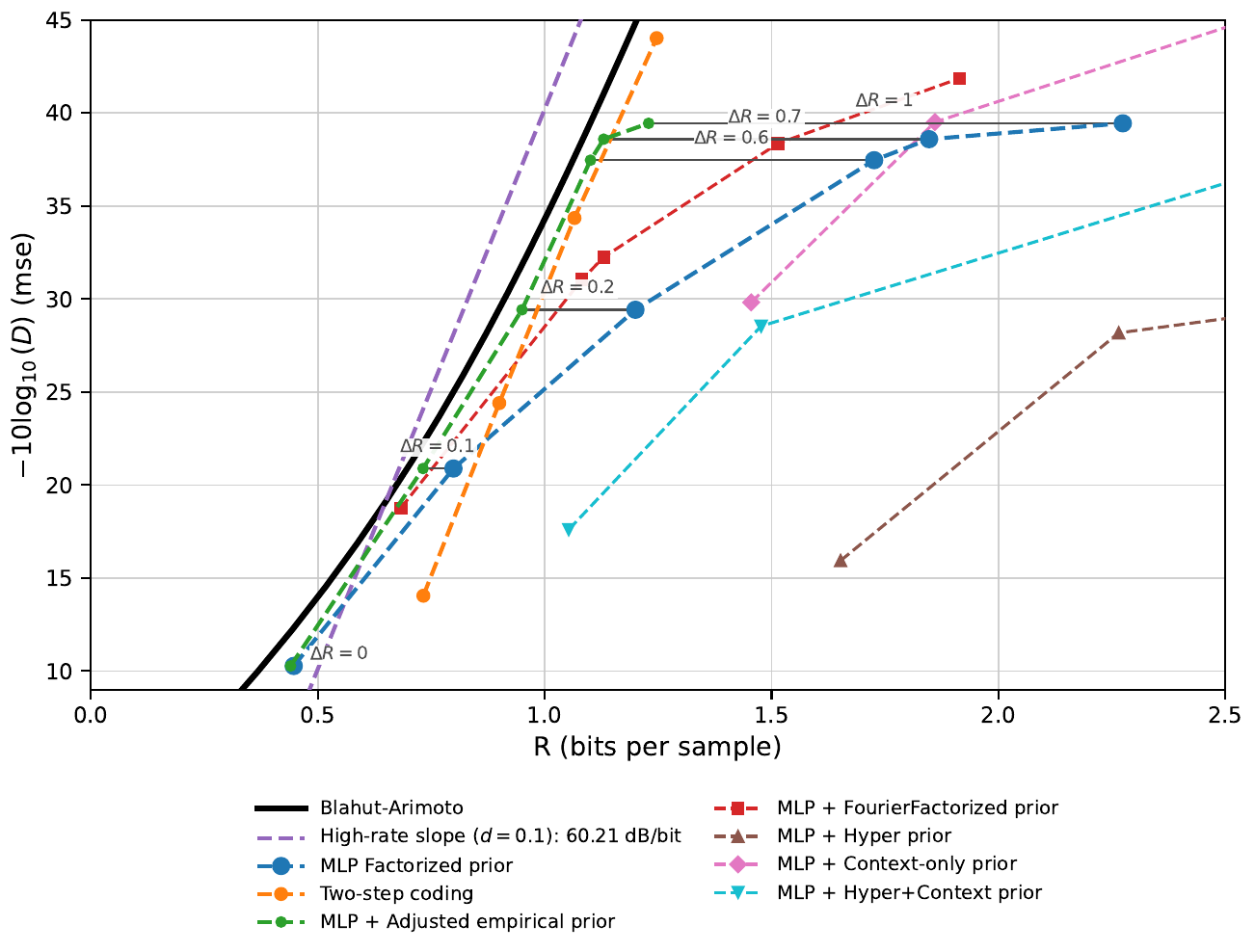}
    \end{subfigure}
    \begin{subfigure}{0.4\textwidth}
        \centering
        \includegraphics[width=\linewidth]
        {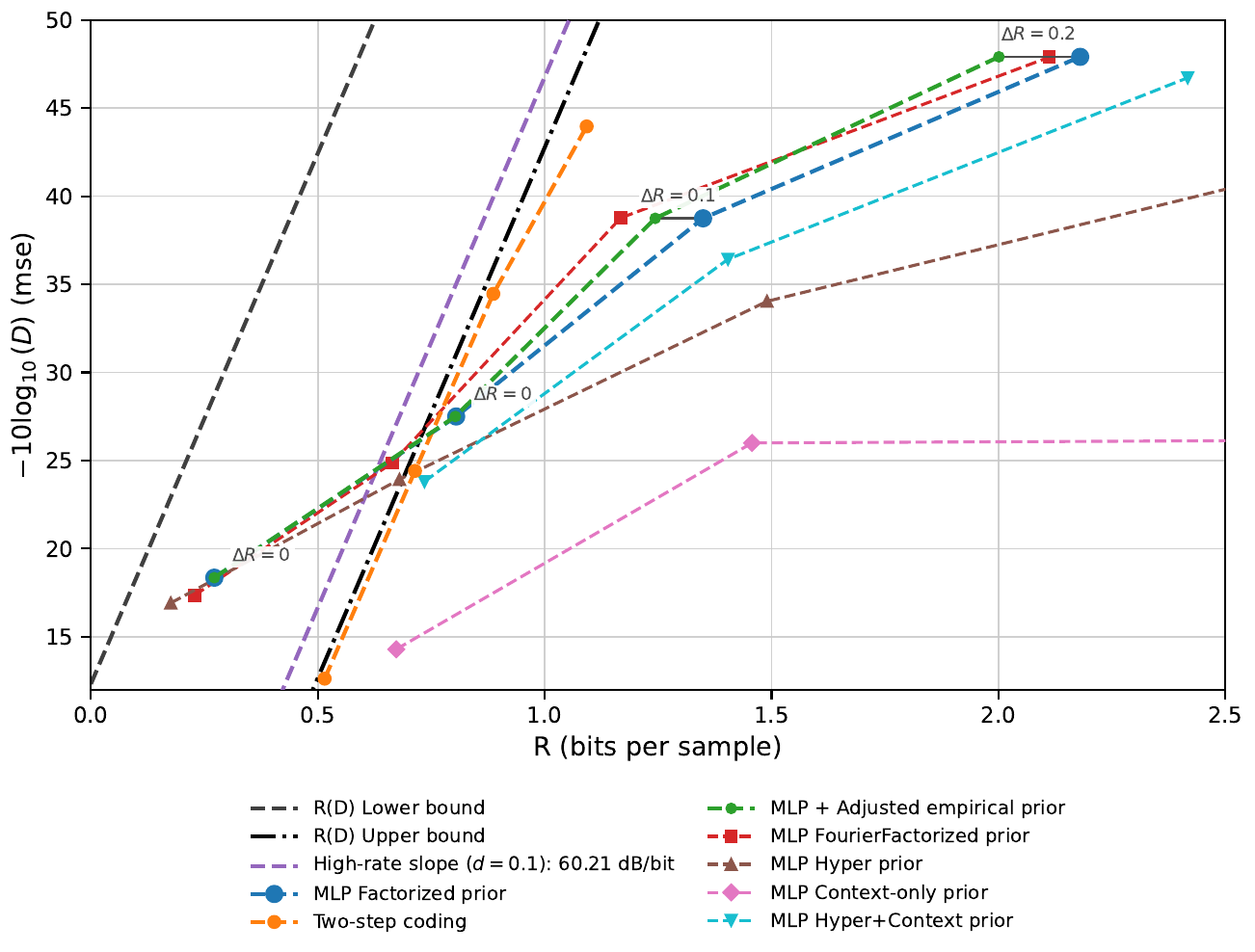}
    \end{subfigure}
    \caption{Rate--distortion performance for the sparse
    Gaussian (top) and piecewise-constant (bottom)
    sources with $n=100$ and $q_0=0.1$. Bounds for piecewise constant source from \cite{rezagah2017compression}.}
    \label{fig:rate-distortion-structured}
\end{figure}

Fig.~\ref{fig:rate-distortion-structured} shows the
rate-distortion performance of neural compression with
a factorized prior for this source, with $n=100$ and $q_0=0.1$. In contrast to the full-information-dimensional sources considered earlier, the performance of neural compression saturates at high rates, resulting in a growing gap to the theoretical rate-distortion benchmark.

\begin{figure}
    \centering
    \includegraphics[width=0.8\linewidth]
    {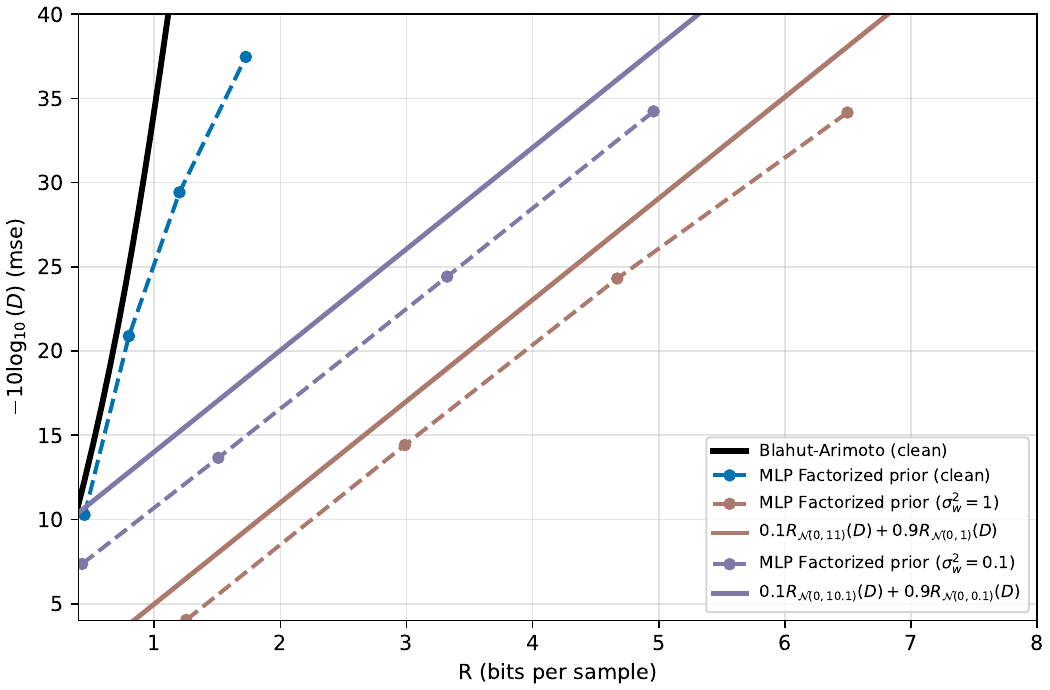}
    \caption{Effect of additive Gaussian noise on the
    rate--distortion performance of NTC
    for the sparse Gaussian source.}
    \label{fig:noisy-sparsegaussian}
\end{figure}

\textbf{Effect of additive noise.}
To further investigate the connection between information dimension and high-rate saturation, we consider a noisy version of the sparse Gaussian source, $\tilde{X}_i=X_i+W_i$, where
$W_i\stackrel{\rm i.i.d.}{\sim}\Nc(0,\sigma_W^2)$
is independent of the source.
For any $\sigma_W^2>0$, the information dimension of the resulting process equals one, even though for small $\sigma_W^2$ the source remains approximately sparse. As shown in Fig.~\ref{fig:noisy-sparsegaussian}, adding
a small amount of Gaussian noise eliminates the observed high-rate saturation. This suggests a connection between the high-rate limitations of neural compression and the information dimension of the source.

\textbf{Piecewise-constant source.}
We next consider a structured source with memory.
Let $\Xv=(X_i)_{i\in\Z}$ be a stationary first-order Markov
process with transition distribution
$X_{i+1}\mid X_i=x_i\sim
(1-q_0)\delta_{x_i}+q_0\Uc_{[0,1]},$
where $q_0\in(0,1)$. At each step, the process either
retains its previous value with probability $1-q_0$
or jumps to a new value drawn uniformly from $[0,1]$
with probability $q_0$. As with the sparse Gaussian
source, its information dimension is $\mathrm{d}=q_0$.
A length-$n$ realization can be represented by its
jump locations and, on average, $1+(n-1)q_0$
continuous-valued levels.

Fig.~\ref{fig:rate-distortion-structured} shows
the performance of neural compression for this source
with $n=100$ and $q_0=0.1$. Similar to the memoryless
sparse Gaussian source, we observe saturation at high
rates and a growing gap to the theoretical benchmark.
While both sources exhibit similar high-rate behavior,
as we show in the next section, the mechanisms underlying
their suboptimality appear to be different.

\section{Understanding and Mitigating High-Rate Saturation}

\subsection{Role of entropy modeling}

The entropy model used in the experiments so far is the
factorized prior~\cite{ballé2018variational}, which assumes
independence across latent coordinates and models their
marginal cumulative distribution functions (CDFs) using
small neural networks. To assess the contribution of
entropy-model mismatch to the observed suboptimality,
we first replace the learned prior with an empirical
one estimated from the latent codes of 10 million
source realizations, keeping the learned transforms
fixed. This coding scheme is presented in Fig.~\ref{fig:rate-distortion-structured} as \emph{adjusted empirical prior}.

We also investigate whether more expressive entropy models jointly trained with the transforms
can alleviate high-rate saturation. To improve the accuracy
of the learned marginal distributions, a Fourier-based
approach was proposed in~\cite{de2024fourier}.
The independence assumption across latent coordinates
can also be relaxed through conditional distributions,
as in the hyperprior model~\cite{ballé2018variational}.
In addition, we consider context-based entropy models,
which use previously decoded latent coordinates to model
the distribution of the current coordinate
~\cite{minnen2018joint,minnen2020channel}.
Fig.~\ref{fig:rate-distortion-structured} compares the
performance of these entropy models for both structured
sources. While the Fourier-based factorized model provides
a small improvement at intermediate rates, none of the
considered learned entropy models eliminates high-rate
saturation.

These results suggest that the mechanisms underlying
high-rate suboptimality depend on the source structure.
For the memoryless sparse Gaussian source, much of the gap
can be reduced by replacing the learned prior with an
empirical one. For the piecewise-constant source, however,
neither this adjustment nor the use of more expressive
entropy models resolves high-rate saturation. These
observations suggest that entropy-model mismatch alone
cannot explain the observed suboptimality and motivate
a closer examination of the learned latent representations. 

\subsection{Analysis of learned latent representations}

As described in Section~\ref{sec:prelim-neural-compression}, the latent dimension of all neural compressors studied in this work is set to 1000. To identify how many of these coordinates are informative, we compute the entropy of the learned distribution of each quantized latent coordinate and sort them in decreasing order. We repeat this analysis for networks trained at different rates.

\begin{figure}
    \centering
    \begin{subfigure}{0.4\textwidth}
        \centering
        \includegraphics[width=\linewidth]{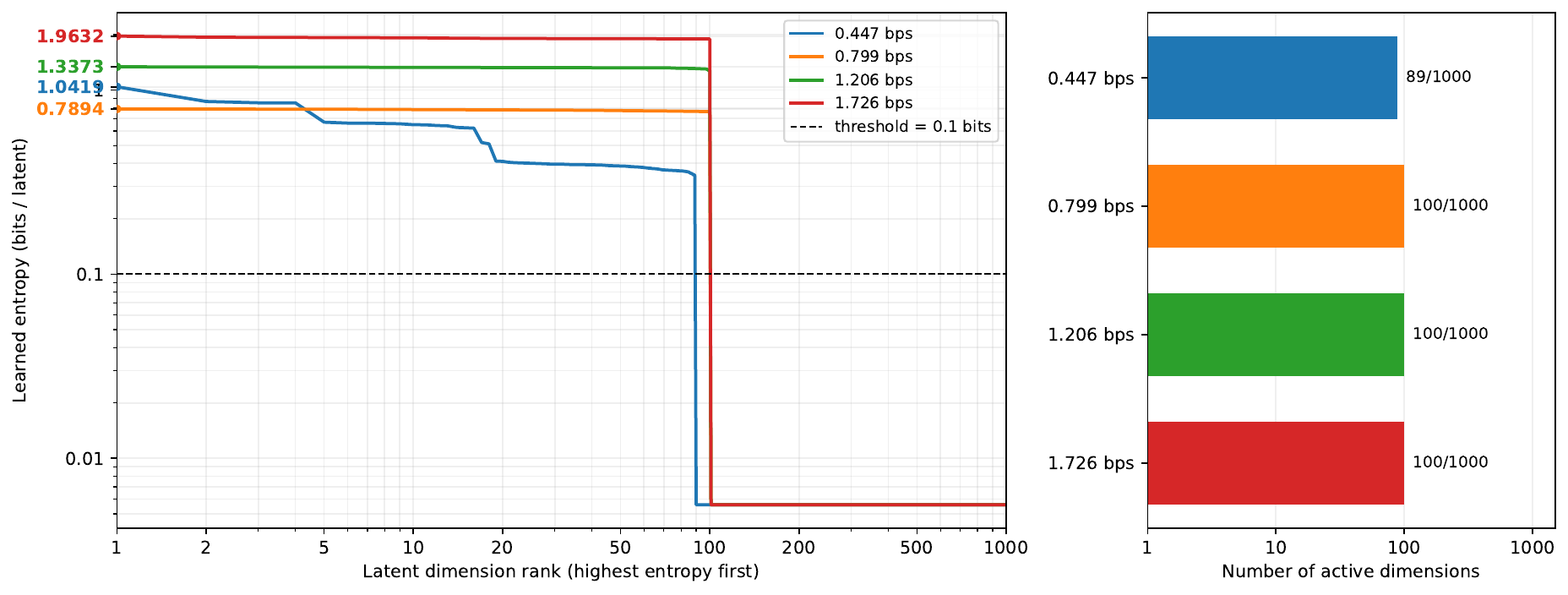}
    \end{subfigure}
    % \hfill
    \begin{subfigure}{0.4\textwidth}
        \centering
        \includegraphics[width=\linewidth]{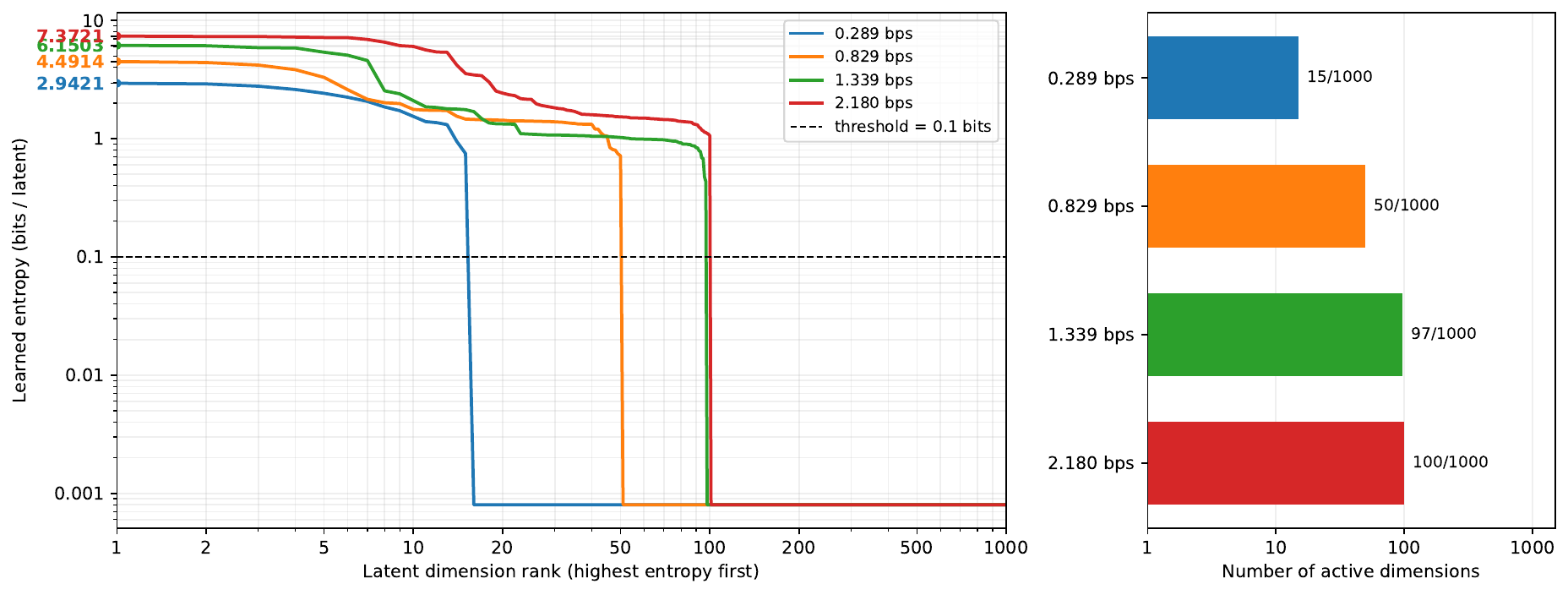}
    \end{subfigure}
    
    \caption{Entropy of latent dimensions for NTC trained on sparse Gaussian (top) and piecewise constant (bottom) source ($n=100$, $q_0=0.1$). Left: Sorted values of entropy for the available 1000 dimensions. Right: Number of latent coordinates having a learned entropy greater than 0.1.}
    \label{fig:active-latents}
\end{figure}

Figure~\ref{fig:active-latents} shows that, for the memoryless sparse Gaussian source, around 100 latent coordinates have non-negligible entropy, almost independently of the operating rate, while the remaining 900 carry almost no information. In contrast, for the piecewise constant source, the number of active latent coordinates increases with the rate, reaching 100, the ambient dimension of the input.

This difference highlights two interesting observations. First, at high rates, the neural compressors behave similarly for the two sources, using as many latent coordinates as the ambient dimension of the input. Second, at intermediate rates, the different structures of the sources are reflected in their learned representations. While the compressor still uses around 100 latent coordinates for the memoryless sparse Gaussian source, it uses considerably fewer coordinates for the 1-Markov piecewise constant source.

\subsection{Structure-aware compression}

We next investigate whether high-rate saturation can be alleviated by explicitly incorporating source structure into the compression scheme. Recall that both the sparse Gaussian and piecewise-constant sources admit compact representations consisting of discrete location information and continuous-valued amplitudes. Rather than relying on end-to-end training to discover such representations, we explicitly separate and encode these two components, an approach we refer to as \emph{two-step coding}.

The encoder first extracts the locations and values of the nonzero samples for the sparse Gaussian source, or the jump locations and corresponding constant levels for the piecewise-constant source. The two components are then encoded as: 
\begin{enumerate}[leftmargin=1.3em]
    \item \textbf{Location coding.}
    The spike or jump locations are represented by a binary
    sequence, which is entropy-coded at a rate close to its
    empirical entropy rate.

    \item \textbf{Value coding.}
    The nonzero amplitudes of the sparse Gaussian source
    and the constant levels of the piecewise-constant source
    are compressed using NTC pretrained on
    i.i.d.\ Gaussian and uniform sources, respectively.
\end{enumerate}

The decoder reconstructs the source  from the decoded locations and values. Importantly, the rate required to describe the locations is independent of the quantization resolution, while only the continuous-valued component requires increasingly fine quantization as distortion decreases. This separation explicitly exploits the low information dimension of the source.

As shown in Fig.~\ref{fig:rate-distortion-structured}, the proposed two-step coding substantially improves  performance for both sources, alleviating high-rate saturation and closely following the theoretical rate-distortion benchmarks. These results suggest that the observed saturation is not inherent to scalar quantization and highlight the importance of representations that efficiently capture the discrete and continuous components of structured sources. Note that lossless coding of locations may be suboptimal at low rate but becomes less costly relative to the total rate at high rates.

\section{Discussion \& Conclusions}

In this work, we investigated the rate-distortion performance of neural compression for several stylized stochastic sources with known theoretical benchmarks. While neural compression closely follows the high-rate behavior of the rate--distortion function for sources with information dimension one, it exhibits saturation and a growing suboptimality gap for the structured sources studied. The disappearance of saturation upon adding small Gaussian noise to the sparse Gaussian source further suggests a connection between information dimension and high-rate suboptimality.

Our analysis of latent representations and entropy models reveals distinct sources of suboptimality. For the memoryless sparse Gaussian source, much of the gap can be attributed to entropy-model mismatch, whereas for the piecewise-constant source, the gap persists even with more expressive entropy models, suggesting limitations in the learned transforms. The improved performance of structure-aware coding highlights the importance of representations that explicitly exploit the discrete and continuous components of structured sources. These findings provide guidance for designing neural compression architectures tailored to source structure.

\begin{footnotesize}
\noindent\textbf{Acknowledgment.}
A.Z. and S.J. were supported by NSF CCF-2237538. S.S.B and J.Z were supported by NSF-CCF-2112665.
\end{footnotesize}

\bibliographystyle{IEEEtran}
\bibliography{references}

\end{document}